\documentclass[12pt,a4paper,english,superscriptaddress,aps,nofootinbib]{revtex4}
\usepackage[utf8]{inputenc}
\usepackage[T1]{fontenc}
\usepackage{lmodern}
\usepackage[utf8]{inputenc}
\usepackage{amsmath,amssymb,amsfonts,bm}
\usepackage{mathtools}
\usepackage{graphicx}
\usepackage{xcolor}
\usepackage{booktabs}
\usepackage{microtype}
\usepackage{enumitem}
\usepackage{hyperref}
\usepackage{orcidlink}

\newcommand{\dd}{\mathrm{d}}
\newcommand{\bzero}{\beta_0}

\newcommand{\atZ}{\big|_{\chi=0}}

\begin{document}

\title{Spinoptics and the effective shadow area of a Kerr black hole}

\author{F. C. E. Lima\orcidlink{0000-0002-9773-710X}}
\email{cleiton.estevao@ufabc.edu.br}
\affiliation{Centro de Matem\'atica, Computa\c c\~ao e Cogni\c c\~ao (CMCC), Universidade Federal do ABC (UFABC), Av. dos Estados 5001, CEP 09210-580, Santo Andr\'e, S\~ao Paulo, Brazil}

\author{F. M. Belchior\orcidlink{0009-0006-8675-7849}}
\email{fernandobelcks7@gmail.com}
\affiliation{Departamento de F\'isica, Universidade Federal da Para\'iba, Centro de Ci\^encias Exatas e da Natureza, 58051-970, Jo\~ao Pessoa, Para\'iba, Brazil}

\begin{abstract}
\noindent \textbf{Abstract:} We determine the leading helicity correction to the effective shadow area of a slowly rotating Kerr black hole by combining a partial-wave expansion of electromagnetic absorption with a WKB approximation for radial transmission. At high frequencies, the difference between the frequency-averaged capture areas for opposite helicities is proportional to the spin component along the propagation direction and inversely proportional to frequency. For axial incidence, frame dragging reduces capture for co-rotating radiation. At the same time, the redistribution of angular weights offsets half of this reduction. This cancellation gives the mean capture area and the leading diffraction phase the same fractional helicity correction. Equatorial reflection symmetry guarantees equal absorption for both helicities at every frequency and for any subextremal spin.\vspace{0.25cm}

\end{abstract}


\maketitle

\newpage

\section{Introduction}\label{sec:intro}

In geometric optics, unstable spherical photon orbits determine the boundary between capture and escape for light incident on a Kerr black hole \cite{Amo2024}. This boundary generalizes the Schwarzschild critical cone and encloses a well-defined capture area in the impact-parameter plane \cite{Leite2017}. Interpreting the horizon-scale images of M87$^*$ and Sagittarius A$^*$ also requires accounting for emission and radiative transfer in the surrounding plasma \cite{EHTM872025,EHTSgrA2022V}. To isolate capture at finite wavelength, we consider a plane wave incident on the black hole in vacuum. Its absorption cross section is the time-averaged power entering the horizon divided by the incident intensity \cite{VicenteCardoso2022,Bautista2025}.

In Schwarzschild spacetime, the absorption cross section oscillates about the geometric capture area as successive partial waves cross their transmission thresholds \cite{KonoplyaZhidenko2024,OuldElHadj2025}. The spacing and damping of these oscillations reflect the orbital frequency and instability of the circular photon orbit \cite{Decanini2011}. Partial-wave calculations extend this description to scalar waves in Kerr spacetime \cite{Macedo2013}. For electromagnetic waves, rotation also makes scattering sensitive to helicity \cite{Bautista2023, FrolovKoek2025}. Leite et al. \cite{LeitePLB} found that, for incidence along the spin axis, the helicity coefficients fitted to the mean cross section and to the phase of its oscillations were nearly equal at small spin. Their subsequent calculations established how absorption varies with inclination \cite{Leite2018}. The axial fits leave open why the mean and the phase acquire nearly equal fractional corrections.

Spin optics describes how helicity affects the trajectories of localized light in stationary gravitational fields \cite{FrolovShoom2011,HarteOancea2022,Shoom2024}. This dependence appears in wave-packet deflections derived from Maxwell’s equations \cite{Oancea2020,Frolov2020} and in calculations of polarized scattering in Kerr spacetime \cite{FrolovShoom2012,FrolovKoek2025}. Almeida examined how the position of a critical ray varies with azimuth on the observer’s screen \cite{Almeida2026}. Thus, the absorption cross section sums the horizon flux over all incident partial waves and yields a single area \cite{LeitePLB,Leite2018}. If a proposed shadow contour encloses the frequency-averaged capture area, the linear correction fixes only the azimuthal mean of its radial displacement from the Schwarzschild circle.

We derive the axial helicity coefficients for a source-free Maxwell field minimally coupled to the asymptotically flat Kerr geometry. We first differentiate the partial-wave cross section with respect to spin at zero rotation and then take the high-frequency limit. Thereby, for axial incidence, frame dragging shifts the radial transmission threshold and defines the leading helicity correction to the diffraction phase. Rotation also redistributes incident power among the angular modes, offsetting half the change in mean capture area caused by the threshold shift. This cancellation explains why the mean area and the leading diffraction phase acquire the same fractional correction. Rotational covariance gives the linear response its cosine dependence on inclination. For equatorial incidence, reflection symmetry guarantees equal absorption for both helicities at every frequency and for any sub-extremal spin.

This paper is organized as follows. Sect. II introduces the partial-wave description of electromagnetic absorption by a Kerr black hole and identifies the angular and radial contributions to the absorption cross section at first order in spin. In Sect. III, we derive the helicity corrections to the frequency-averaged capture area and the leading diffraction phase. In Sect. IV, our findings are announced.

\section{General formalism}\label{secII}

We consider electromagnetic waves outside of an asymptotically flat Kerr black hole \cite{Kerr1963, FrolovKoek2025}. In this framework, let $M$ be the black hole mass and $J$ its signed angular momentum about a fixed $+z$ axis. We write $a=J/M$ for the specific angular momentum and $\chi=a/M$ for the dimensionless spin \cite{Bautista2025}. In Boyer-Lindquist coordinates $(t,r,\theta,\phi)$ \cite{BoyerLindquist1967}, the line element is
\begin{align}\nonumber
    \mathrm{d}s^2=&-\left(1-\frac{2Mr}{\rho^2}\right)\mathrm{d}t^2-\frac{4Mar\sin^2\theta}{\rho^2}\,\mathrm{d}t\,\mathrm{d}\phi+\frac{\rho^2}{\Delta}\,\mathrm{d}r^2+\rho^2\,\mathrm{d}\theta^2\\
    &+\left(r^2+a^2+\frac{2Ma^2r\sin^2\theta}{\rho^2}\right)\sin^2\theta\,\mathrm{d}\phi^2,
\end{align}
where $\rho^2=r^2+a^2\cos^2\theta$ and $\Delta=r^2-2Mr+a^2$. For $|\chi|<1$, the event horizon is located at $r_+=M+\sqrt{M^2-a^2}$.

We adopt the slow-rotation regime $|\chi|\ll1$ and expand about Schwarzschild at fixed $M$ and $r>2M$. To first order in $\chi$, the line element becomes
\begin{align}
    \mathrm{d}s^2\simeq-f \mathrm{d}t^2+f^{-1}\,\mathrm{d}r^2+r^2\bigl(\mathrm{d}\theta^2+\sin^2\theta\,\mathrm{d}\phi^2\bigr)-\frac{4Ma}{r}\sin^2\theta\,\mathrm{d}t\,\mathrm{d}\phi,
\end{align}
where $f=1-\frac{2M}{r}$. The component $g_{t\phi}$ is the only term linear in spin and describes frame dragging. The horizon radius satisfies $r_+/M=2+\mathcal{O}(\chi^2)$, while its angular velocity $\Omega_H=a/(2Mr_+)$ gives $M\Omega_H\simeq \chi/4$.

To accomplish our purpose, let us measure the inclination $i$ from the $+z$ axis to the propagation direction $\hat{n}$ of the incident wave. Here, the helicity $h=+1$ denotes photon angular momentum parallel to $\hat{n}$ and is co-rotating for $a>0$ and $i=0$. In this case, the absorption cross section in terms of $\sigma_h$ is defined as\footnote{Throughout this work, we adopt $G=c=1$. Furthermore, $\hat{n}$ is a unit vector.}
\begin{align}
    \Sigma_h=\frac{\sigma_h}{\pi M^2} \qquad \mathrm{and} \qquad \Sigma_{\rm o}=\frac{\Sigma_+-\Sigma_-}{2}.
    \label{Eq1}
\end{align}
To determine how the helicity asymmetry $\Sigma_{\mathrm{o}}$ defined in Eq. \eqref{Eq1} depends on the inclination $i$, we expand the Kerr absorption cross section to first order in $\chi$ at fixed dimensionless frequency $x=M\omega$. A reflection through a meridional plane containing the propagation direction $\hat{\boldsymbol{n}}$ leaves $i$ unchanged and reverses both the black hole spin and the photon helicity. Therefore, the two helicities have the same cross section at $\chi=0$ and acquire equal and opposite first-order corrections in $\chi$. The zeroth-order geometry is Schwarzschild, so its spherical symmetry requires the linear correction to depend on the spin through its projection along the incident direction, $\boldsymbol{J}\cdot\hat{\boldsymbol{n}}=J\cos i$. Thus, the positive-helicity response for axial incidence fixes the linear helicity asymmetry at every inclination, i.e.,
\begin{align}
    \frac{\partial\Sigma_{\rm o}(x,i)}{\partial\chi}\Bigg\vert_{\chi=0}=\cos i\,\frac{\partial\Sigma_{+}(x,0)}{\partial\chi}\Bigg\vert_{\chi=0}.
    \label{Eq2}
\end{align}
One highlights that the reflection $(t,r,\theta,\phi)\mapsto(t,r,\pi-\theta,\phi)$ is an isometry of the same Kerr metric. It preserves the horizon energy flux and relates $\Sigma_h(x,i;\chi)$ to $\Sigma_{-h}(x,\pi-i;\chi)$. At $i=\pi/2$, both helicities therefore give equal cross sections at every frequency, including at finite spin. Consequently, the spherical symmetry gives helicity equality for every $i$ at $a=0$. We will use the separated Teukolsky variable of spin weight $s=-1$ and phase $\mathrm{e}^{i(m\phi-\omega t)}$ \cite{Teukolsky,TeukPress}. Meanwhile, the angular function satisfies $\int|S_{\ell m}(\theta;c)\mathrm{e}^{im\phi}|^2\dd\Omega=1$, where $c=a\omega=\chi x$ \cite{Goldberg,Berti}. Therefore, at the north pole, only $m=1$ survives for this spin weight. Thus, writing $w_\ell(c)=4\pi|S_{\ell1}(0;c)|^2$ and $\Gamma_{\ell m}$ for the modal energy transmission factor \cite{LeitePLB,Leite2018}, one has 
\begin{align}
    \Sigma_+(x,0;\chi)=\frac{1}{x^2}\sum_{\ell=1}^\infty w_\ell(\chi x)\,\Gamma_{\ell1}(x,\chi),
    \label{Eq3}
\end{align}
The sum in Eq. \eqref{Eq3} runs over the electromagnetic multipoles $\ell=1,2,\ldots$, with the azimuthal number fixed at $m=1$ for positive-helicity incidence along the $+z$ axis. For each $\ell$, $w_\ell(\chi x)$ gives the angular weight of that partial wave in the incident field. For $x=M\omega>0$, the angular expansion $w_{\ell}(\chi x)$ boils down to 
\begin{align}
    w_\ell(\chi x)\equiv 4\pi\left|S_{\ell\,1}(0;\chi x)\right|^2\simeq (2\ell+1) \left[1+\frac{2\chi x}{\ell^2(\ell+1)^2}\right].
    \label{Eqw}
\end{align}
Meanwhile, the radial transmission factor $\Gamma_{\ell\,1}(x,\chi)$ is the ratio of the signed energy flux into the horizon, $\dot E^H_{\ell\,1}$, to the incident energy flux at infinity, $\dot{E}^{\mathrm{inc}}_{\ell\,1}$, for the same partial wave. Thus, let $\mathcal{T}_{\ell\,1}(x,\chi)$ be the amplitude of the ingoing Detweiler radial wave at the horizon for unit incident amplitude at infinity. We can write $\mathcal{T}_{\ell\,1}=T_0+\chi T_1$, where $T_0$ is the zero-spin transmission amplitude and $T_1$ is its first spin derivative at $\chi=0$, with $\ell$ and $x$ constants. Since the horizon-frame frequency for $m=1$ is $\omega-\Omega_H$ and $M\Omega_H=\chi/4+O(\chi^3)$, conservation of energy flux gives 
\begin{align}
    \Gamma_{\ell\,1}(x,\chi)\simeq |T_0|^2+\chi\left[2\,\operatorname{Re}(T_0^*T_1)-\frac{|T_0|^2}{4x}\right].
\end{align}
Therefore, for the same axial direction and positive frequency, spin reversal relates the two helicities through the constraint $\Sigma_{-}(x,0;\chi)=\Sigma_{+}(x,0;-\chi)$. 

To derive the first-order correction to the angular weight $w_\ell$ in Eq. \eqref{Eqw}, we expand the Kerr angular eigenfunctions about $c=0$ at fixed $x$, with $c=\chi x$. For spin weight $s=-1$, the unperturbed eigenfunctions are the spin-weighted spherical harmonics $Y_{\ell m}^{(s=-1)}$, with angular eigenvalues $A_{\ell m}(0)=K_\ell\equiv\ell(\ell+1)$. In eigenvalue form, the angular Teukolsky operator acquires the linear perturbation $-2c\cos\theta$. The diagonal matrix element of $\cos\theta$ is $m/K_\ell$, which gives $A'_{\ell m}(0)=-2m/K_\ell$. Its off-diagonal elements mix neighboring multipoles and determine how rotation redistributes incident power among them. For positive-helicity incidence along the $+z$ axis, $m=1$, and we write $Y_\ell\equiv Y_{\ell 1}^{(s=-1)}$. Furthermore, defining $C_{j\ell}\equiv\int_{S^2}Y_j^*\cos\theta\,Y_\ell\,d\Omega$, one obtains the coupling between adjacent multipoles from the recurrence relation for spin-weighted spherical harmonics \cite{Goldberg,Berti}, i.e., 
\begin{align}
     C_{j,j-1}=\frac{j^2-1}{j\sqrt{4j^2-1}} \qquad \mathrm{with} \qquad j\geq2 .
    \label{Eq4}
\end{align}

At the pole the phases can be chosen equal, so that $Y_j(0)=\sqrt{(2j+1)/(4\pi)}$. Adopting this choice, first-order perturbation of the normalized angular eigenvector gives
\begin{align}
 \frac{\partial_c S_{\ell1}(0;0)}{Y_\ell(0)}=2s\!\sum_{j=\ell\pm1}\frac{C_{j\ell}}{K_\ell-K_j}
\sqrt{\frac{2j+1}{2\ell+1}}=\frac{\ell^{-2}-(\ell+1)^{-2}}{2\ell+1} =\frac{1}{K_\ell^2}.
 \label{Eq5}
\end{align}
For $\ell=1$ the lower matrix element vanishes. Thus, $w_\ell(0)=2\ell+1$ and $w'_\ell(0)=2(2\ell+1)/K_\ell^2$. Now, we write $\Gamma_\ell=\Gamma_{\ell1}(x,0)$ and split the derivative of Eq. \eqref{Eq3} into the angular and radial terms, viz., $D_{\rm ang}+D_{\rm rad}$. Within this framework, one obtains
\begin{align}
    xD_{\rm ang}=2\sum_{\ell=1}^\infty\left[\frac{1}{\ell^2}-\frac{1}{(\ell+1)^2}\right]\Gamma_\ell.
    \label{Eq6}
\end{align}
Eq. \eqref{Eq6} yields the angular contribution to the linear-in-spin Kerr absorption response. It arises from the spin dependence of the spheroidal weights in Eq. \eqref{Eqw}, which multiply the transmission factors evaluated at zero spin, $\Gamma_\ell=\Gamma_{\ell 1}(x,0)$. Summing the bracketed terms from $\ell=1$ to $\ell=N$ gives $1-(N+1)^{-2}$. At zero spin, flux conservation gives $0\leq\Gamma_\ell\leq1$, and $\Gamma_\ell\to1$ as $x\to\infty$. Therefore, the dominated convergence theorem yields $xD_\mathrm{ang}\to2$ without frequency averaging. Meanwhile, the dipole ($\ell=1$) contributes $3/2$ to this limit, so low multipoles supply a substantial part of the leading angular response.

Now, we turn to the radial contribution $D_{\rm rad}$, which comes from the spin dependence of the Kerr transmission factors. To determine how rotation shifts the transmission threshold, we use the dimensionless variables $u=r/M$, $y=r_*/M$, and $f=1-2/u$. To obtain the radial contribution $D_{\rm rad}$, we expand the electromagnetic Detweiler equation for Kerr at fixed $x$, $\ell$,
and $m$ \cite{Detweiler}. In terms of the dimensionless tortoise coordinate $y$, the radial equation is $X_{yy}-\mathcal U X=0$. Since $\mathrm{d}u/\mathrm{d}y=(u^2-2u+\chi^2)/(u^2+\chi^2)$
is even in $\chi$, the tortoise transformation contributes no term at first order in spin. Then, the radial potential takes the form
\begin{align}
    \mathcal{U}(u;x,\ell,m,\chi)\simeq\frac{fK_\ell}{u^2}-x^2+\chi\,\mathcal U_1(u;x,\ell,m).
    \label{EqU}
\end{align}
Therefore, expanding the Kerr radial potential at fixed $u$ yields
\begin{align}
    \mathcal{U}_1\equiv\partial_\chi\mathcal U\atZ=m\bigg\{&\frac{4x}{u^3}+ f\bigg[-\frac{2x}{K_\ell u^2}+\frac{4u-10}{x u^5}-\frac{3u^2-20u+30}{K_\ell x u^6}\bigg]\bigg\}.
    \label{Eq7}
\end{align}
Here, one has $f=1-2/u$.

To determine how slow rotation shifts the radial transmission threshold, we treat $L=\ell+\frac{1}{2}$ as continuous and write $K_\ell=L^2-\frac{1}{4}$. At fixed frequency $x=M\omega$ and azimuthal number $m$, let $u_{\rm pk}(L,x,\chi)$ denote the radial position of the potential maximum. We define the threshold $L_*(x,\chi)$ by $\mathcal{U}_{\rm pk}(L_*,x,\chi)=0$, where $\mathcal{U}_{\rm pk}$ denote the potential evaluated at its maximum. The zeroth-order term in Eq. \eqref{EqU} has its maximum at $u=3$. Because $\partial_u\mathcal U_0(3)=0$, the spin-induced displacement of the maximum does not contribute to its height at first order in $\chi$. Therefore, evaluating Eq. \eqref{Eq7} at $u=3$, we arrive at
\begin{align}
    \mathcal{U}_{\rm pk}(L,x,\chi)=\frac{L^2-\tfrac14}{27}-x^2+\chi\left[\frac{4mx}{27}+\mathcal{O}(x^{-1})\right]+\mathcal{O}(\chi^2),
\end{align}
where the large-$x$ estimate is valid near $L\sim\beta_0 x$ and $\beta_0=b_0/M=3\sqrt{3}$. Thus, solving the zero-spin threshold condition and differentiating $\mathcal U_{\rm pk}(L_*,x,\chi)=0$ with respect to $\chi$ yield
\begin{align}
    L_*(x,0)=\bzero x+\mathcal{O}(x^{-1}) \qquad \mathrm{and} \qquad  \partial_\chi L_*\atZ=-\frac{2m}{\bzero}+\mathcal{O}(x^{-2}).
    \label{eq8}
\end{align}
Here, we define $K_\ell=L^2-1/4$. Furthermore, Eq. \eqref{eq8} shows that, at fixed frequency, slow rotation lowers the transmission threshold $L_*$ for co-rotating modes. For axial incidence with $m=1$, this shift reduces the transmission of partial waves near the threshold, yielding a negative radial contribution to the linear spin response of the absorption cross section.

We estimate the transmission probability using the WKB approximation, expanding the radial potential to quadratic order
in the tortoise coordinate about its maximum, as described in Refs. \cite{Schutz,Iyer}. Thus, at large $x$, this gives $\Gamma \simeq g(L-L_*)$ near the transmission threshold, where $g(v)=[1+\exp(2\pi v)]^{-1}$. Meanwhile, for fixed $m$, slow rotation primarily shifts the threshold $L_*$, while the change in the width of the transition is subleading. The resulting linear spin response is $\left.\partial_\chi\Gamma\right|_{\chi=0}\simeq -g'\bigl(L-L_*(x,0)\bigr)\left.\partial_\chi L_*\right|_{\chi=0}$.

We highlight that as the frequency increases, $L_*$ passes through successive partial waves. Thus, the frequency averaging retains the smooth part of the radial response, obtained by integrating over $L$ with the axial weight $(2\ell+1)/x^2=2L/x^2$. Furthermore, once $-g'$ is even and has unit integral, this averaging yields
\begin{align}
    \overline{D}_{\rm rad}&\simeq \frac{\partial_\chi L_*}{x^2}\int 2L[-g'(L-L_*)]\,\dd L\simeq \frac{2L_*\partial_\chi L_*}{x^2}.
 \label{eq9}
\end{align}
Here, $\overline{D}_{\rm rad}$ is the local frequency average of the radial contribution $D_{\rm rad}$. At large $x$, the transition is centered at $L_*\simeq\beta_0 x$, well above the lower end of the partial-wave spectrum. The exponential decay of $g'$ then allows the integral in Eq. \eqref{eq9} to be extended to the entire real line in $L-L_*$. Substituting Eq. \eqref{eq8} into \eqref{eq9} gives $x\overline{D}_{\rm rad}\to-4$ for axial incidence with $m=1$\footnote{For incidence along the positive rotation axis, only the $m=1$ modes contribute because the spin-weight $-1$ spheroidal harmonics evaluated at the north pole vanish for all other values of $m$.}.

Finally, for incidence at an angle $i$ to the rotation axis, rotating the axial state $|\ell,1\rangle$ gives a superposition of azimuthal modes. At zero spin, the weight of each mode in the partial-wave sum is $(2\ell+1)|d^\ell_{m1}(i)|^2$, where $d^\ell_{m1}(i)$ is a Wigner rotation matrix element \cite{Goldberg}. Eq. \eqref{Eq7} and the ingoing boundary condition at the horizon\footnote{With the time dependence $\mathrm{e}^{-i\omega t}$, we impose a purely ingoing boundary condition at the future horizon, $X_{\ell m}(y)\sim T_{\ell m}\mathrm{e}^{-i(x-mM\Omega_H)y}$ as $y\to-\infty$, Further more details, see Ref. \cite{Detweiler}.} imply that $\left.\partial_\chi\Gamma_{\ell m}\right|_{\chi=0}$ is proportional to $m$. Therefore, the inclination dependence of the radial response is determined by the expectation value of $J_z/\hbar$ in the rotated state,
\begin{align}
    \sum_{m=-\ell}^\ell m\,|d^\ell_{m1}(i)|^2=\cos i .
    \label{eq10}
\end{align}
Note that Eq. \eqref{eq10} shows that, for each multipole $\ell$, the radial term at inclination $i$ equals its axial value multiplied by $\cos i$. Subtracting this term from the total linear spin response in Eq. \eqref{Eq2} verifies that the sum of the terms arising from the angular weights has the same inclination dependence.

\section{Capture Area and Diffraction}\label{s3}

In the slow-rotation regime, the coupling between photon helicity and black hole angular momentum modifies the electromagnetic absorption cross section through both the angular distribution of the incident radiation and the radial transmission of partial waves. In this section, we investigate how these two effects determine the leading spin-optical corrections to the effective capture area and the diffraction phase. 

\subsection{Spinoptical corrections to capture and diffraction}\label{seciiia}

Now, let us examine the helicity asymmetry of the electromagnetic absorption cross section in the slow-rotation regime. In light of the preceding results, the linear spin response arises from two competing effects, i.e., the redistribution of incident power among angular modes and the displacement of the radial transmission threshold. Taking the high-frequency limit after evaluating the spin derivative at $\chi=0$, and combining Eqs. \eqref{Eq2}, \eqref{Eq6}, and \ref{eq9}, we obtain the leading frequency-averaged helicity response for an arbitrary incidence angle $i$, viz., 
\begin{align}
    \lim_{x\to\infty}x\,\partial_\chi\overline\Sigma_{\rm o}(x,i)\atZ=-2\cos i,                     \label{eq11}
\end{align}
and
\begin{align}
    \overline\sigma_+-\overline\sigma_-&\simeq-\frac{4\pi a}{\omega}\cos i.
    \label{eq12}
\end{align}
Eq. \eqref{eq12} keeps the term linear in $a$ and leading in $1/\omega$ in the stated order of limits. The factor of two between the half-difference in Eq. \eqref{Eq1} and the full difference is included. For $a\cos i>0$ the counter-rotating polarization has the larger mean area. Equal incident intensities in the two helicities eliminate the linear correction from unpolarized absorption.

\begin{figure}[!ht]
    \centering
    \includegraphics[width=0.9\textwidth]{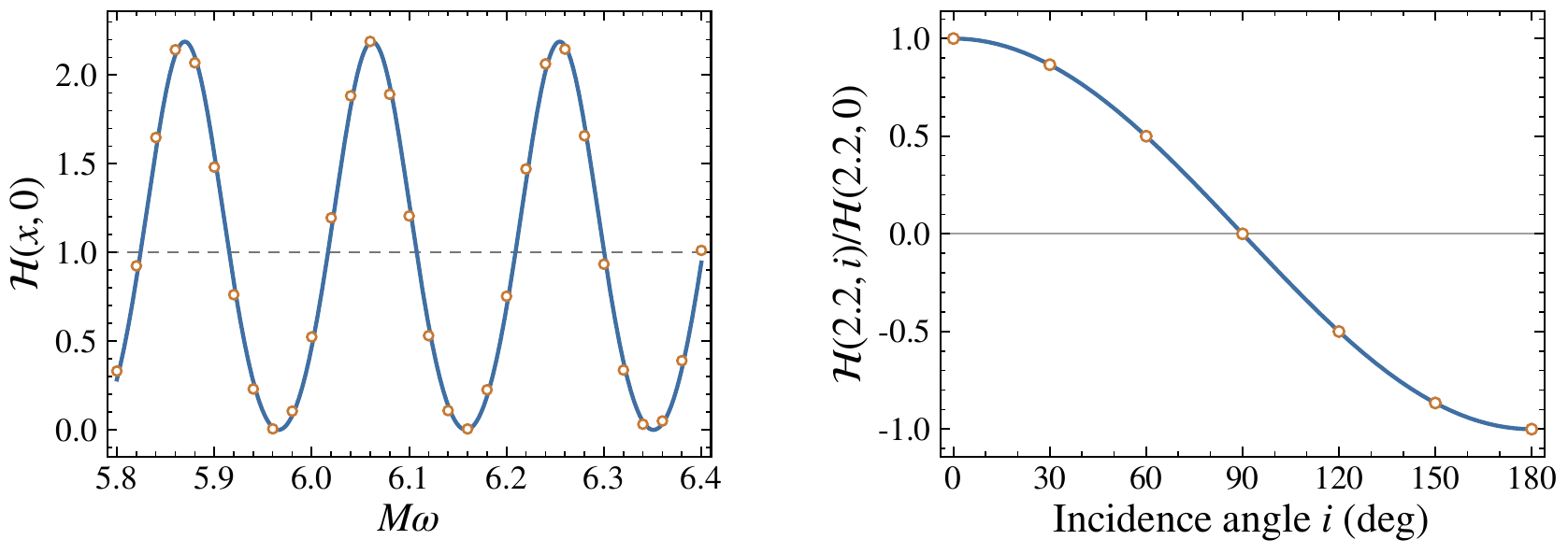}\\ \vspace{-1cm}
    \begin{center}
        (a) \hspace{8cm} (b)\vspace{-1cm}
    \end{center}
    \caption{Helicity response of the electromagnetic absorption cross section. (a) Axial response $\mathcal{H}(x,0)$ (markers) as a function of $x=M\omega$. The solid curve represents the leading high-frequency expression, Eq. \eqref{eq14}, and the dashed line marks its unit mean. (b) Normalized response $\mathcal{H}(2.2,i)/\mathcal{H}(2.2,0)$ (markers) vs. the incidence angle $i$. The solid curve represents $\cos i$, showing the vanishing helicity asymmetry at equatorial incidence and its sign reversal across the equatorial plane.}
    \label{fig1}
\end{figure}

Although Eq. \eqref{eq12} describes the leading frequency-averaged helicity asymmetry, the monochromatic absorption cross section retains an oscillatory contribution associated with the discrete structure of the partial-wave spectrum. To characterize these oscillations and isolate the leading frequency dependence of the helicity asymmetry in the slow-rotation regime, we introduce the dimensionless response function, viz.,
\begin{align}
    \mathcal{H}(x,i)=-\frac{x}{2}\,\partial_\chi\Sigma_{\rm o}(x,i)\atZ.
    \label{eq13}
\end{align}
To determine the oscillatory behavior of $\mathcal{H}(x, i)$, we first examine the radial contribution to the linear spin response. The radial response involves the kernel $-g'(v)=(\pi/2)\operatorname{sech}^2(\pi v)$, sampled at $v=L-L_*(x,0)$ with $L=\ell+1/2$. Its Fourier transform at $2\pi k$ is $\pi k/\sinh(\pi k)$, with unit value at $k=0$. Poisson summation over the half-integer values of $L$ introduces the factor $(-1)^k$. The zero harmonic reproduces the frequency-averaged radial response in Eq. \eqref{eq9}, while the nonzero harmonics describe the diffraction oscillations. Combining this expansion with the angular contribution, $xD_{\rm ang}\to 2$, we obtain the leading high-frequency response for axial incidence, viz.,
\begin{align}
    \mathcal{H}(x,0)\simeq 1+4\sum_{k=1}^\infty\frac{(-1)^k\pi k}{\sinh(\pi k)}\cos(2\pi k\bzero x).
    \label{eq14}
\end{align}
The monochromatic oscillations have finite amplitude in $\mathcal{H}$ even as the dimensional area difference decays with increasing frequency. Figs. \ref{fig1}(a) and \ref{fig1}(b) present the numerical results for $\mathcal{H}(x,0)$ vs. the dimensionless frequency $M\omega$ and $\mathcal{H}(2.2,i)/\mathcal{H}(2.2,0)$ vs. the incidence angle $i$, respectively.

Fig. \ref{fig1}(a) shows that the axial helicity response exhibits persistent oscillations around its asymptotic mean value, $\overline{\mathcal{H}}(x,0)\to1$, reflecting the discrete nature of the partial-wave spectrum. The close agreement between the numerical results and Eq. \eqref{eq14} confirms that the spin-induced displacement of the radial transmission threshold governs these oscillations at leading order. Meanwhile, Fig. \ref{fig1}(b) reveals the characteristic $\cos i$ dependence of the normalized helicity response, demonstrating that the absorption asymmetry vanishes for equatorial incidence and reverses sign as the propagation direction crosses the equatorial plane.

The harmonic expansion in Eq. \eqref{eq14} enables us to establish a connection between the oscillatory behavior of the helicity response and the spin-induced displacement of the radial transmission threshold. Specifically, the phase of the first harmonic is determined by $2\pi L_*$, which approaches $2\pi\beta_0 x$ in the Schwarzschild limit at high frequencies. According to Eq. \eqref{eq8}, the coupling between photon helicity and black hole rotation introduces a phase shift of $-4\pi h\chi/\beta_0$ for axial incidence. The corresponding fractional correction is $-2h\chi/(27x)$ for each helicity. Remarkably, Eq. \eqref{eq12} shows that the frequency-averaged absorption cross section acquires the same fractional correction relative to the Schwarzschild geometric capture area, $27\pi M^2$. Following the extended sinc approximation introduced by Leite et al. \cite{LeitePLB}, in which $\Delta b_1$ and $\Delta c_1$ characterize the helicity-dependent corrections to the diffraction phase and the mean absorption cross section, respectively, we identify the coefficients at first order in $\chi$ as
\begin{align}
    (\Delta b_1)_{\rm lin}=(\Delta c_1)_{\rm lin}=-\frac{2}{27}.
    \label{eq15}
\end{align}
This supplies an asymptotic explanation of the near-equality seen in the fit over $2.5\leq x\leq4$. A fit over a finite band can also absorb subleading frequency dependence. The phase comes from the radial threshold alone. The angular term is essential to the equality with the fractional mean.

\subsection{Effective shadow area}
\label{sec:IIIB}

The absorption cross section contains diffraction oscillations around a smooth capture contribution. We define the latter by averaging $\sigma_h$ over the dimensionless frequency $x=M\omega$, keeping the spin $\chi$ and inclination $i$ constant. Thus, $\overline{\sigma}_h$ is
\begin{align}
 \overline\sigma_h(x,i;\chi)=\frac1d\int_{-d/2}^{d/2}
 \left[1+\cos\left(\frac{2\pi v}{d}\right)\right]
 \sigma_h(x+v,i;\chi)\,dv.
 \label{eq:IIIB-average}
\end{align}
Here, $v$ is a dimensionless frequency offset and $d$ is the averaging width. The weight is normalized to unity. Since the leading oscillations in Eq. \eqref{eq14} have period $1/\beta_0$ with $\beta_0=b_0/M=3\sqrt3$, we choose $d=4/\beta_0$ to average over four periods. This prescription suppresses the diffraction oscillations retaining low-order finite-frequency terms.

For $\overline\sigma_h>0$, we have that the effective shadow area radius is
\begin{align}
 b_{\mathrm{eff},h}=\sqrt{\frac{\overline\sigma_h}{\pi}} \qquad \mathrm{with} \qquad b_S(x)=\left.b_{\mathrm{eff},h}\right|_{\chi=0}.
 \label{eq:IIIB-effective-radius}
\end{align}
keeping $x$ constant, its linear variation is $\delta b_{\mathrm{eff},h}=\delta\overline\sigma_h/[2\pi b_S(x)]$. Since $b_S(x)\to b_0=3\sqrt3M$ at high frequency, Eq. \eqref{eq12} yields
\begin{align}
 \frac{b_{\mathrm{eff},h}-b_S(x)}{b_0}\simeq-\frac{h\chi}{27x}\cos i \qquad \mathrm{and} \qquad \frac{\Delta b_{\mathrm{eff}}}{b_0}\simeq-\frac{2\chi}{27x}\cos i,
 \label{eq:IIIB-radius-splitting}
\end{align}
where $\Delta b_{\mathrm{eff}}=b_{\mathrm{eff},+}-b_{\mathrm{eff},-}$. These expressions retain the term linear in spin and dominant in $x^{-1}$, with the spin derivative taken before the high-frequency limit, as in Sec. \ref{seciiia}.

\begin{figure}[!ht]
 \centering
 \includegraphics[width=0.90\textwidth]{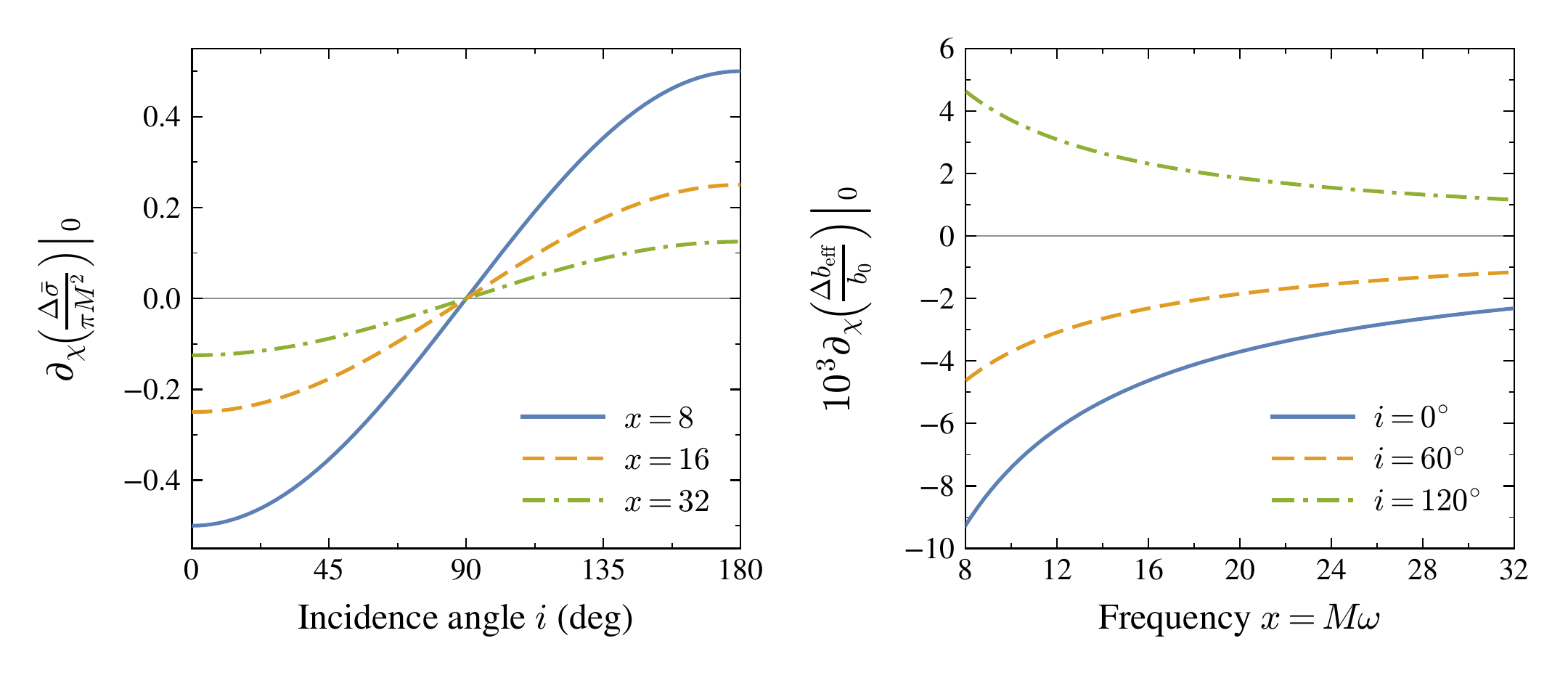}\\ \vspace{-1cm}
 \begin{center}
     (a) \hspace{8cm} (b) \vspace{-1cm}
 \end{center}
 \caption{Leading zero-spin derivatives of the helicity differences in (a) smooth capture area and (b) equal-area radius, from Eqs. \eqref{eq12} and \eqref{eq:IIIB-radius-splitting}. Here, $\Delta$ denotes the full $h=+1$ minus $h=-1$ difference.}
 \label{fig:IIIB-projected}
\end{figure}

\begin{figure}[!ht]
 \centering
 \includegraphics[width=0.90\textwidth]{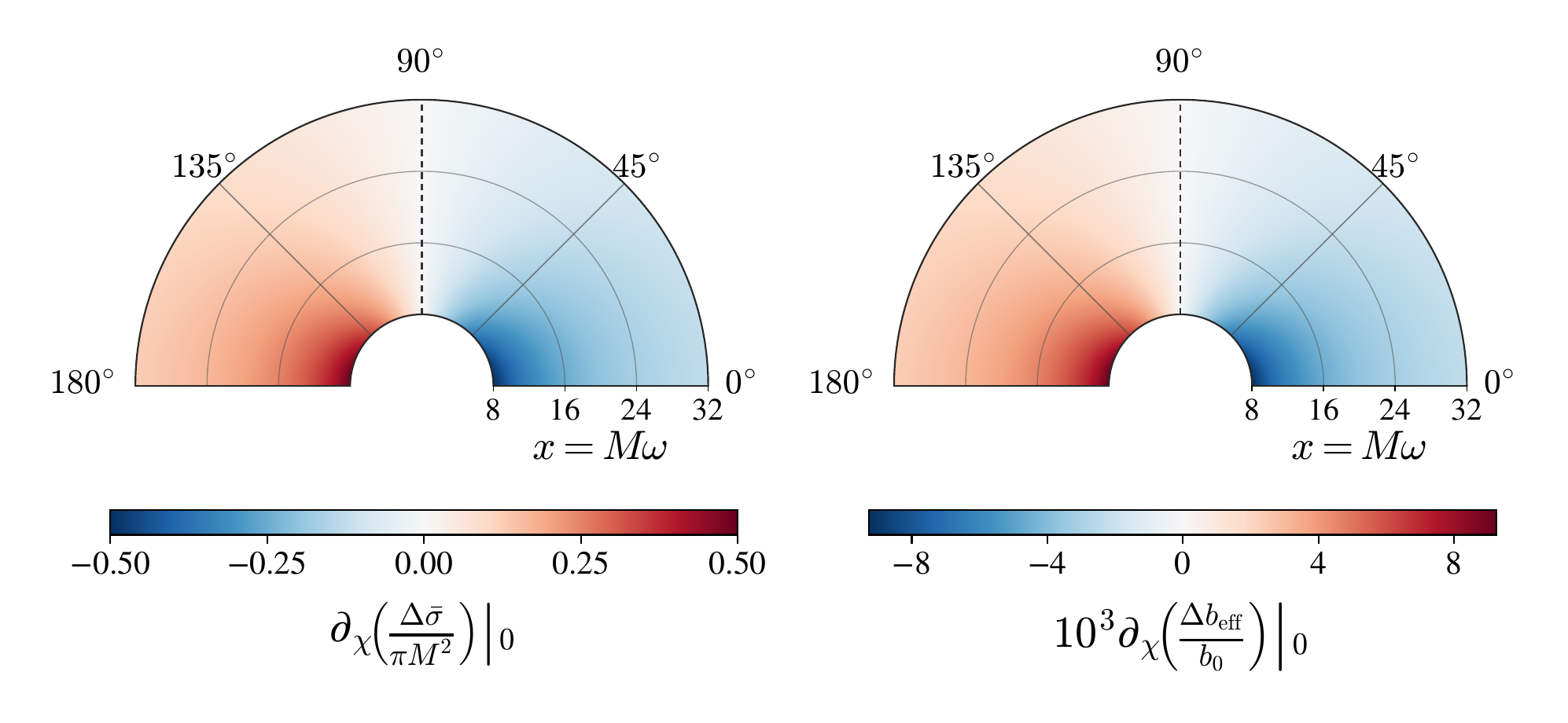}\\ \vspace{-1cm}
 \begin{center}
     (a) \hspace{8cm} (b) \vspace{-1cm}
 \end{center}
 \caption{Helicity differences in (a) smooth capture area and (b) equal-area radius. Colors show their leading spin derivatives at $\chi=0$, with (b) scaled by $10^3$. The radial coordinate is $x=M\omega$, and the polar angle is $i$. Dashed lines mark equatorial incidence, where both responses vanish.}
 \label{fig:IIIB-polar}
\end{figure}

Figs. \ref{fig:IIIB-projected} and \ref{fig:IIIB-polar} display the common $\cos i/x$ dependence of the area and radius differences. Positive-helicity radiation has the smaller effective radius when $\chi\cos i>0$. Reversing the spin projection interchanges the two helicities, while increasing the frequency suppresses their splitting. At equatorial incidence, both differences vanish. As established in Sec. \eqref{secII}, this equality follows from the exact reflection symmetry of Kerr and holds beyond the slow-rotation and high-frequency limits.

\begin{figure}[!ht]
 \centering
 \includegraphics[width=0.75\textwidth]{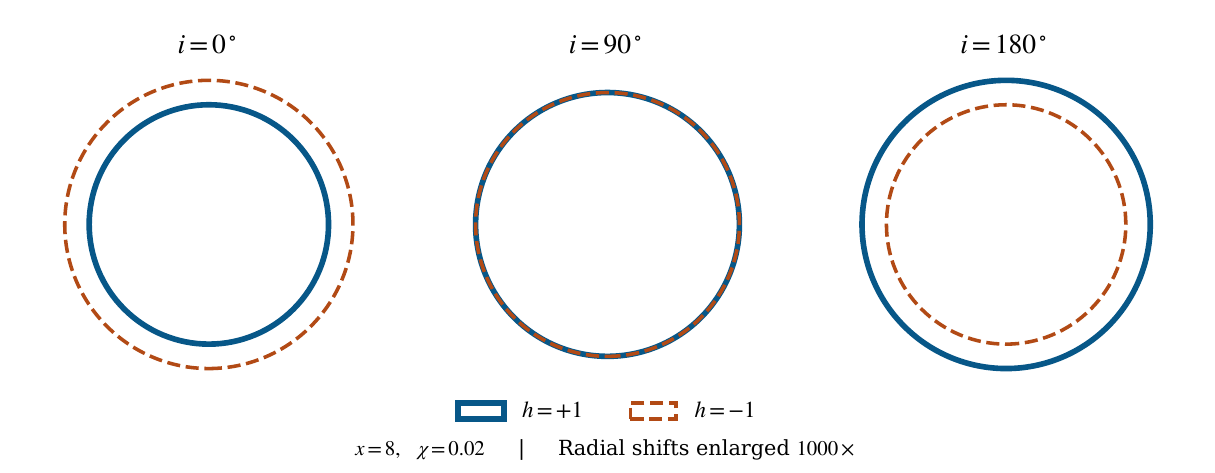}
 \caption{Equivalent circles for the two helicities at $x=8$ and $\chi=0.02$. The displayed radii are $1+10^3(b_{\mathrm{eff},h}-b_S)/b_0$, evaluated to leading order. The circles represent integrated absorption.}
 \label{fig:IIIB-circles}
\end{figure}

In the slow-rotation regime, we write the Kerr shadow contour as $R(\phi)=b_0+\delta R(\phi)$, where $b_0$ is the critical impact parameter in the zero-spin limit and $\delta R(\phi)$ describes a small radial deformation. To first order in this deformation, the enclosed area depends only on its azimuthal average, viz.,
\begin{align}
    \mathcal{A}=\frac12\int_0^{2\pi}R^2(\phi)\,d\phi=\pi b_0^2+2\pi b_0q_0+\mathcal{O}(\delta R^2) \qquad \mathrm{with} \qquad q_0=\frac1{2\pi}\int_0^{2\pi}\delta R(\phi)\,d\phi.
 \label{eq:IIIB-contour-area}
\end{align}
If this area is identified with $\overline\sigma_h$, absorption constrains $q_0$. A dipolar displacement and higher angular harmonics integrate to zero at first order. So, their amplitudes cannot be inferred from the cross section alone. Fig. \ref{fig:IIIB-circles} illustrates the equivalent circles for three incidence directions.

For the illustrative values $M=4\times10^6M_\odot$ and
$\nu=230\,\mathrm{GHz}$, restoring units gives $x=2\pi GM\nu/c^3\simeq2.85\times10^{13}$ and $\Delta b_{\mathrm{eff}}/b_0\simeq-2.60\times10^{-15}\chi\cos i$. We conclude that the dimensional splitting is
\begin{align}
 \Delta b_{\mathrm{eff}}\simeq
 -\frac{\lambda_\infty}{\pi\sqrt{27}}\,\chi\cos i \qquad \mathrm{with} \qquad \lambda_\infty=\frac{c}{\nu},
 \label{eq:IIIB-dimensional-splitting}
\end{align}
whose coefficient is approximately $-80\,\mu\mathrm m$ at this frequency. This estimate concerns the finite-wavelength correction to integrated capture. Relating it to a polarized image requires the emission model and radiative transfer through the surrounding plasma.

\section{Conclusions}\label{s4}

We have derived the leading helicity correction to the frequency-averaged electromagnetic capture area of a Kerr black hole in the slow-rotation regime. The correction combines a shift of the radial transmission threshold with a redistribution of incident power among angular modes. For co-rotating radiation, the threshold shift reduces capture, while the angular contribution offsets half of this reduction. This partial cancellation explains why the axial mean area and the leading diffraction phase acquire the same fractional correction.

Rotational covariance fixes the linear response at arbitrary inclination through the spin projection along the propagation direction. The resulting smooth area difference is $\overline{\sigma}_+-\overline{\sigma}_-\simeq-4\pi a\cos i/\omega$. Reversing this projection interchanges the ordering of the two helicities, and equal incident intensities cancel the linear correction in unpolarized absorption. Equatorial reflection yields a stronger result, i.e., the two helicities have identical absorption cross sections at every frequency and for any sub-extremal spin. This equality holds independently of the asymptotic expansion.

The monochromatic helicity difference also contains diffraction oscillations arising from the discrete partial-wave spectrum. These oscillations contribute at the same order in inverse frequency as the smooth helicity splitting. Therefore, the frequency averaging provides the prescription used here to isolate the smooth capture area and define its associated equal-area radius.

The radius splitting inherits the dependence on spin projection and inverse frequency. If the area of a proposed shadow contour is identified with the averaged absorption cross section, the result constrains only the azimuthal mean of its radial deformation. Thus, a translational displacement of the contour and higher angular harmonics require additional spatial information.

\section*{Acknowledgment}

This work was supported in part by the São Paulo Research Foundation (FAPESP) through the grant 2025/05176-7 (F. C. E. Lima), and by the National Council for Scientific and Technological Development (CNPq) with grant 151845/2025-5 (F. M. Belchior).

\section*{Conflicts of interest/Competing interest}

The authors declare that they have no competing interests.

\section*{Data availability}

No data was used for the research described in this article.

\bibliographystyle{apsrev4-2}
\bibliography{refs}

\end{document}